\documentclass{article}
\usepackage{microtype,graphicx,subcaption,booktabs}
\usepackage[hyperfootnotes=false]{hyperref}

\usepackage[preprint]{preprint}
\usepackage{amsmath,amssymb}

\icmltitlerunning{Discovering Physical Variables through Paired Three-Body Simulations}
\hypersetup{pdftitle={Discovering Physical Variables through Paired Three-Body Simulations},
            pdfsubject={Symbolic regression, scientific discovery, and open-source software for three-body dynamics}}

\begin{document}
\raggedbottom
\twocolumn[
  \icmltitle{Discovering Physical Variables through Paired Three-Body Simulations}

  \begin{icmlauthorlist}
    \icmlauthor{Kai Ruan\hspace{1.8em}}{}
    \icmlauthor{Hao Sun}{}
  \end{icmlauthorlist}
  \begin{center}
  \vspace{2pt}
  {\normalsize Gaoling School of Artificial Intelligence, Renmin University of China}
  \vspace{-4pt}
  \end{center}

  \makeatletter
  \expandafter\gdef\csname icmlcorrespondingauthor@text\endcsname{Hao Sun (\href{mailto:haosun@ruc.edu.cn}{\texttt{haosun@ruc.edu.cn}})}
  \makeatother
  \icmlkeywords{Symbolic regression, scientific discovery, three-body dynamics, open-source software}
  \vskip 0.24in
{\begin{minipage}{\textwidth}
\centering
\includegraphics[width=.92\textwidth]{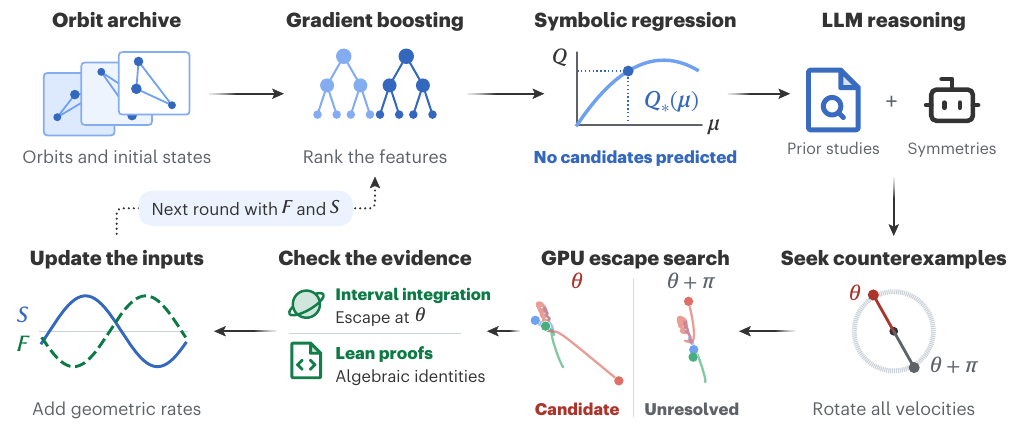}
\captionsetup{hypcap=false}\captionof{figure}{\textbf{Closed-loop variable discovery through paired three-body simulations.}
Archived trajectories train boosted trees to rank candidate inputs for symbolic regression. A language model derives score-preserving transformations, parallel integrations locate diverging trajectory pairs, and interval arithmetic with Lean~4 verification confirms the missing physical variable before updating the feature space and open-source \texttt{threebody} software.}
\label{fig:cycle}
\end{minipage}}
\vskip .14in
]
\printAffiliationsAndNotice{\href{https://pypi.org/project/threebody/}{Python package (\texttt{pip install threebody})} and \href{https://github.com/x66ccff/threebody}{source code}}
\hypersetup{pdfauthor={Kai Ruan, Hao Sun}}
\newif\ifpublicpaper\publicpapertrue

\begin{abstract}
Rotating all three velocities of a periodic figure-eight orbit onto the line of bodies turns a stable cycle into a collision. Yet a symbolic score trained on archived trajectories assigns identical values before and after the rotation. We turn exact ties of symbolic regression formulas into paired simulations that isolate missing physical coordinates. In each round, gradient-boosted trees rank candidate variables, symbolic regression proposes compact laws, and a language model derives score-preserving symmetries. Parallel integrations then locate diverging trajectory pairs, while interval arithmetic and Lean~4 verify the resulting algebraic identities. Lifting planar contraction and stretching rates into three dimensions shows that all nine pairwise distance, radial-velocity, and relative-speed invariants leave Lagrange's cross-scalar unresolved and admit two distinct spatial trajectories. Symbolic regression directly recovers the closed-form signed-area determinant that selects the higher-angular-momentum branch under isotropic velocities. Under anisotropic velocity laws, two unlabeled radial and transverse cohorts identify the branch posterior without trajectory labels, while two consecutive scalar epochs separate the branches at first order in speed and reconstruct the spatial state in microseconds. Verified algebraic barriers and closed-form direction proposals ship continuously in the dependency-free \texttt{threebody} Python package.
\end{abstract}

\begin{figure*}[t]
\centering
\includegraphics[width=.98\textwidth]{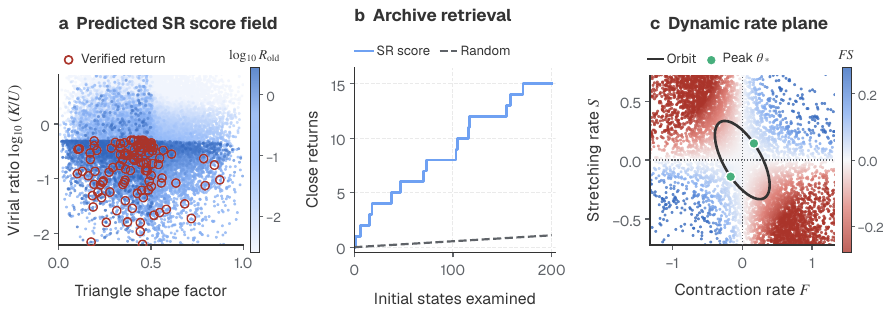}
\caption{\textbf{Predicted symbolic score field across the orbit archive and closed-form planar rate plane.}
\textbf{a}, Predicted return score $\log_{10} R_{\mathrm{old}}$ across archived starts over triangle shape factor and virial ratio $\log_{10}(K/U)$, concentrating verified close returns along the high-score ridge.
\textbf{b}, Top-ranked archive choices enrich close returns more than sevenfold over random ordering.
\textbf{c}, Zero-surface planar triples across contraction and stretching rates $(F,S)$, overlaid with a scalene triangle's closed-form velocity-rotation orbit and analytical maxima $\theta_*, \theta_*+\pi$.}
\label{fig:returns}
\end{figure*}

\section{Introduction}
\label{sec:intro}

Rotating all three velocities together can turn a periodic orbit into a collision. In our three-body archive, a symbolic formula trained to rank near-periodic starts assigns identical scores before and after the rotation. Yet the two trajectories diverge immediately. That exact tie defines the next experiment. Hold the symbolic score fixed, vary the hidden symmetry, simulate the resulting trajectory pairs, and fit their outcome differences. The contrast isolates the physical variable missing from the current representation.

Repeating this cycle links seven complementary tools into an iterative discovery engine, illustrated in Figure~\ref{fig:cycle}. Archived three-body trajectories supply initial empirical coverage. Boosted decision trees \citep{boost} screen candidate inputs before symbolic regression \citep{pse,cranmer2023}, abbreviated SR, fits compact closed-form expressions. A large language model inspects each fitted expression to derive transformations or zero surfaces that hold predictions constant while altering geometry. Parallel numerical integrations search those symmetry families for diverging outcomes. Arbitrary-precision interval integration \citep{arb} and Lean~4 \citep{lean} then certify the dynamical and algebraic steps before feeding the new variable forward.

Across three successive rounds, this loop uncovers a hierarchy of physical invariants for Newtonian three-body motion. In the plane, subtracting shared shape effects moves SR from static side ratios to dynamic contraction and stretching rates whose product admits closed-form optimal orientations without numerical integration. In three dimensions, nine pairwise edge scalars leave Lagrange's cross-scalar \citep{chenciner} unresolved up to a binary spatial choice, where SR recovers the exact cubic determinant selecting the more probable motion. Unlabeled projection cohorts and consecutive scalar epochs extend branch identification to anisotropic velocity laws and prior-free state reconstruction, while verified escape barriers and closed-form direction proposals ship in \texttt{threebody}.

\section{Planar Variable Discovery}
\label{sec:discovery}

\begin{figure*}[p]
\centering
\includegraphics[width=.91\textwidth]{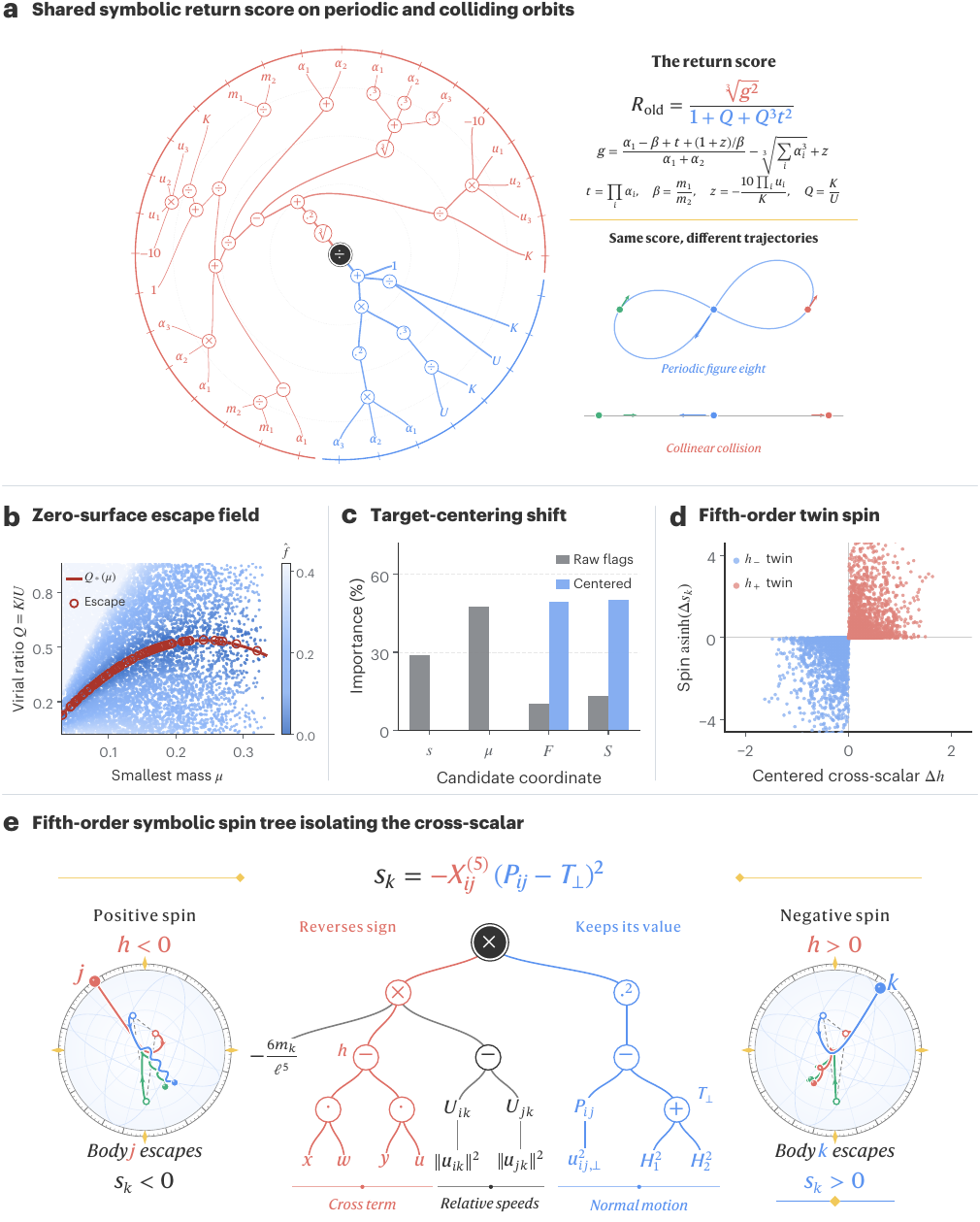}
\caption{\textbf{Counterexample-guided evolution of symbolic trees, zero-surface manifolds, and spatial twin spins.}
\textbf{a}, Radial expression tree of the initial return formula $R_{\mathrm{old}}$, assigning identical scores to the periodic figure-eight orbit \citep{eight} and a collinear collision under shared velocity rotation.
\textbf{b}, First-round zero-surface escape field $\widehat{f}(\mu,Q)$ across bound triples, showing the symbolic zero locus $Q_*(\mu)$ and verified escaping triples.
\textbf{c}, Subtracting each velocity circle's mean outcome removes circle-constant coordinates $(s,\mu)$ and shifts variance to dynamic rates $(F,S)$, moving SR from $(s-s_0)^2$ to $(FS)^4$.
\textbf{d,e}, Across spatial twin pairs sharing $\mathcal{D}$, fifth-order distance derivatives expose Lagrange's cross-scalar $h = x\cdot w - y\cdot u$ inside the symbolic spin tree $s_k = -X_{ij}^{(5)}(P_{ij}-T_\perp)^2$, separating opposite branches.}
\label{fig:evolution}
\end{figure*}

\paragraph{Score-preserving rotations and zero surfaces.}
Our initial archive score $R_{\mathrm{old}}$ combines relative speeds, mutual velocity angles, mass ratios, and the kinetic-to-potential ratio $Q = K/U$. Across the twenty-thousand-orbit archive, $R_{\mathrm{old}}$ concentrates verified close returns along a sharp ridge in shape-virial space and enriches near-periodic starts more than sevenfold at the top of its ranking, as shown in Figure~\ref{fig:returns}a,b. Yet rotating all velocities of the equal-mass figure-eight orbit \citep{eight} at its central crossing onto the body line preserves $R_{\mathrm{old}}$ while producing a collinear collision, illustrated in Figure~\ref{fig:evolution}a. Simulating fresh rotated orbit pairs confirms that $R_{\mathrm{old}}$ ties across every shared rotation, whereas adding edge-projection rates allows boosted trees to separate returning orientations from non-returning ones reliably.

\paragraph{Escapes along a symbolic zero surface.}
A second planar study models the fraction of velocity directions that escape within four dynamical times. From tree-screened inputs, SR identifies a piecewise-linear boundary in the smallest mass fraction $\mu = \min_i m_i / \sum_i m_i$ and virial ratio $Q$:
\begin{equation}
  \widehat{f} = \big|0.47988 - \mu - 0.10730\,Q/\mu\big|.
  \label{eq:zero}
\end{equation}
Solving $\widehat{f}=0$ gives the parabolic locus $Q_*(\mu) = \mu(0.47988-\mu)/0.10730$. Because $0 < \mu \le 1/3$, every triple rescaled onto $Q_*(\mu)$ retains negative total energy while forcing $\widehat{f}=0$ across all planar velocity rotations. Numerical integrations along this zero surface reveal frequent hyperbolic escapes across held-out triples in Figure~\ref{fig:evolution}b, exposing directional structure invisible to static ratios.

\begin{table}[b]
\centering
\caption{\textbf{Target centering shifts SR from static shape to dynamic rates.} Expressions found across three independent runs on identical states, with shortest-to-longest side ratio $s$.}
\label{tab:fits}
\small
\begin{tabular}{lcc}
\toprule
\textbf{SR Run} & \textbf{Raw Flags} & \textbf{Centered Flags} \\
\midrule
First & $(s - 0.562)^2$ & $(F S)^4$ \\
Second & $(s - 0.564)^2$ & $((F - 0.817) S)^4$ \\
Third & $(s - 0.557)^2$ & $0.0677\,F S$ \\
\bottomrule
\end{tabular}
\end{table}

\begin{figure*}[t]
\centering
\includegraphics[width=.98\textwidth]{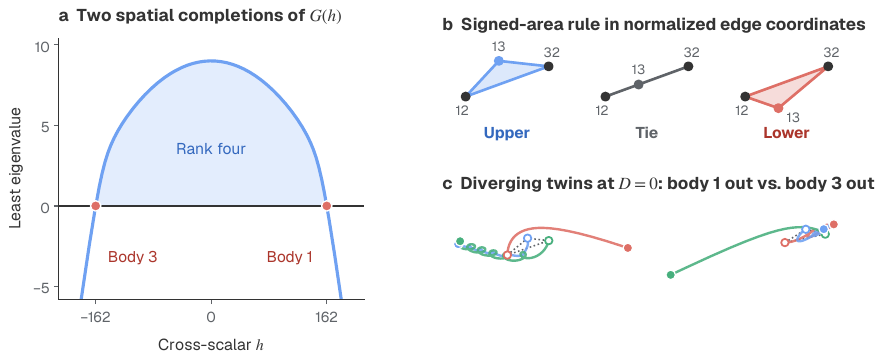}
\caption{\textbf{Nine pairwise scalars admit two spatial trajectories separated by Lagrange's cross-scalar $h$.}
\textbf{a}, Feasible $4\times 4$ Gram matrices form a positive-definite interval whose rank-three endpoints $h_-, h_+$ send different bodies outward.
\textbf{b}, Plotting $(R_{ij}/E_{ij}, V_{ij}/E_{ij})$ across the three edges forms an oriented triangle whose signed area selects the more probable branch.
\textbf{c}, On the tie locus $D=0$ where energy and angular-momentum magnitude match, the two branches eject different bodies.}
\label{fig:spatial}
\end{figure*}

\paragraph{Target centering reveals contraction and stretching rates.}
Fitting raw escape indicators on velocity circles along $Q_*(\mu)$ drives every SR run to the shortest-to-longest side ratio $s$ because $s$ stays constant around any fixed triangle, as listed in Table~\ref{tab:fits}. Subtracting each circle's mean outcome converts the squared loss into an exact pairwise difference objective across orientations and removes all circle-constant inputs. Every SR run then selects the product of two dimensionless dynamic rates, shown in Figure~\ref{fig:evolution}c:
\begin{equation}
  F = \tau\frac{\dot U}{U}, \qquad S = \tau\frac{\dot P}{4P},
  \label{eq:FS}
\end{equation}
where $U = \sum_{i<j} m_i m_j / r_{ij}$ weights short edges, $P = \sum_{i<j} m_i m_j r_{ij}^4$ weights long edges, and $\tau = \sqrt{I/(2K)}$ sets the dynamical time scale from the moment of inertia $I$ and internal kinetic energy $K$.

\paragraph{Closed-form optimal orientations and velocity inversion.}
Physically, $F$ measures how rapidly the closest pair contracts while $S$ measures how rapidly the widest side stretches. Under a shared planar velocity rotation $\theta$, both $F(\theta)$ and $S(\theta)$ vary sinusoidally and trace a centered ellipse in the $(F,S)$ plane, shown in Figure~\ref{fig:returns}c. Evaluating $(F_0, S_0)$ at $\theta=0$ and $(F_\perp, S_\perp)$ at $\theta=\pi/2$ yields the two antipodal maxima of $FS$ in closed form, $\theta_* = \frac{1}{2}\operatorname{atan2}(F_0 S_\perp + F_\perp S_0,\, F_0 S_0 - F_\perp S_\perp) \pmod{\pi}$, with zero trajectory integration. Testing only these two analytical angles uncovers far more escaping triples than random antipodal pairs. On any scalene planar triangle, the six velocity components satisfy two center-of-mass constraints, one inertia-rate identity, and one angular-momentum identity. Because $r_{ij}^{-1}$ and $r_{ij}^4$ weight three unequal edges differently, $(F,S)$ supply two independent linear equations that invert the planar velocity field uniquely.

\section{Spatial Branches and Determinant}
\label{sec:spatial}

\begin{figure*}[t]
\centering
\includegraphics[width=.98\textwidth]{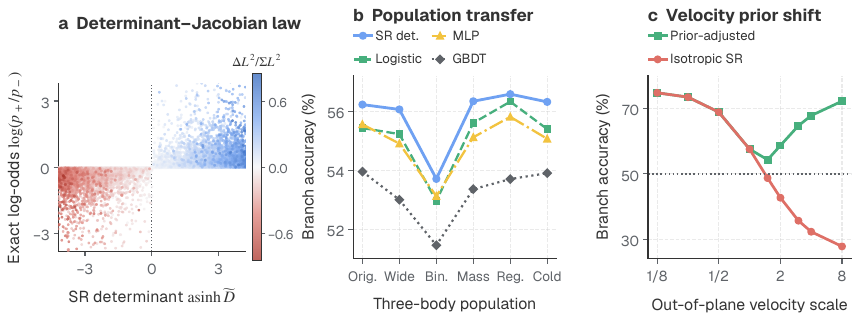}
\caption{\textbf{Determinant--Jacobian equivalence, population transfer, and velocity-prior shifts.}
\textbf{a}, Across held-out spatial triples, the dimensionless SR determinant $\widetilde{D}$ shares the exact sign of analytical Jacobian log-odds $\log(p_+/p_-)$ and angular-momentum asymmetry $\Delta L^2/\Sigma L^2$.
\textbf{b}, Branch accuracy across six three-body populations: the zero-parameter SR determinant outperforms logistic regression over all twenty-two cubic determinants, multilayer perceptrons, and boosted trees on every population.
\textbf{c}, Scaling out-of-plane velocity dispersion shifts branch odds and motivates learning the velocity law from unlabeled cohorts.}
\label{fig:transfer}
\end{figure*}

\paragraph{Nine edge scalars and Lagrange's cross-scalar.}
Extending edge rates to three dimensions and arbitrary triangle symmetries motivates recording all three squared edge lengths, radial velocity products, and squared relative speeds for known masses $(m_1, m_2, m_3)$:
\begin{equation}
  \mathcal{D} = \big(E_{ij},\, R_{ij},\, V_{ij}\big)_{(ij)\in\{12,32,13\}},
  \label{eq:D}
\end{equation}
with $E_{ij}=\|q_i-q_j\|^2$, $R_{ij}=(q_i-q_j)\cdot(v_i-v_j)$, and $V_{ij}=\|v_i-v_j\|^2$. Because gravitational accelerations are distance-weighted combinations of edge vectors, $\mathcal{D}$ fixes total energy and the first two time derivatives of every squared distance. Writing $x=q_1-q_2$, $y=q_3-q_2$, $u=v_1-v_2$, and $w=v_3-v_2$, $\mathcal{D}$ determines every entry of the $4\times 4$ Gram matrix $G(h)$ of $(x,y,u,w)$ except how $x\cdot w + y\cdot u$ divides between its two terms. Their difference
\begin{equation}
  h = x\cdot w - y\cdot u
  \label{eq:h}
\end{equation}
is Lagrange's cross-scalar \citep{chenciner}. Searching for spatial pairs that share $\mathcal{D}$ uncovers symmetric integer starts whose squared distances agree through fourth order and separate at fifth order in time. Feeding fifth-order squared-distance derivatives $X_{ij}^{(5)} = d^5 E_{ij}/dt^5$ into SR isolates $h$ inside the symbolic spin tree $s_k = -X_{ij}^{(5)}(P_{ij}-T_\perp)^2$, where $P_{ij}$ is the squared velocity perpendicular to edge $ij$ and $T_\perp$ sums the squared out-of-plane relative velocities, as shown in Figure~\ref{fig:evolution}d,e.

\paragraph{Two-branch Gram geometry and Bayes risk.}
Differentiating $G(h)$ with respect to $h$ produces invertible off-diagonal blocks and zero diagonal blocks. Distinct positive semidefinite completions therefore have disjoint null spaces, so any strict convex mixture has rank four. Four vectors in $\mathbb{R}^3$ satisfy $\mathrm{rank}\,G \le 3$, leaving at most the two rank-three interval endpoints $h_- < h_+$ realizable in three-dimensional space, as shown in Figure~\ref{fig:spatial}a. Under any conditional velocity density invariant to orthogonal velocity rotations, a change of variables weights each branch inversely by its Jacobian $J_s = |\det DT|$. That Jacobian ratio yields branch probabilities $p_s = J_s^{-1}/(J_-^{-1} + J_+^{-1})$ and exact Bayes risk $R^* = \mathbb{E}[\min(p_-, p_+)\mathbf{1}\{Y_- \neq Y_+\}]$. Across isotropic triples, this irreducible ambiguity accounts for half the classification error of a neural predictor trained on $\mathcal{D}$, and supplying $h$ removes much of the remaining gap.

\paragraph{Symbolic recovery of the signed-area determinant.}
\begin{figure*}[t]
\centering
\includegraphics[width=.98\textwidth]{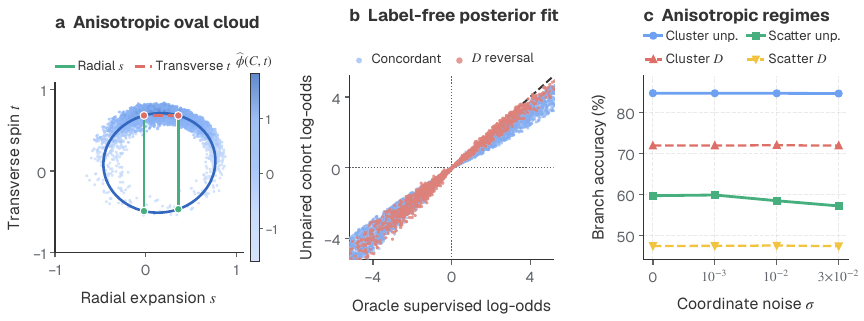}
\caption{\textbf{Unpaired radial and transverse cohorts recover anisotropic branch laws without labels.}
\textbf{a}, Simulated rotating-cluster observations $(s,t)$ and zero-label fitted log-density $\widehat{\phi}(C,t)$ across a context slice of Lagrange's normalized quartic oval $|z|^2+2r|z-f|=1$, where alternating radial ($s$) and transverse ($t$) chords identify the branch law almost everywhere.
\textbf{b}, Across held-out rotating-cluster triples, zero-label unpaired log-odds match supervised oracle log-odds along the diagonal, including prior-reversal states where isotropic $D$ flips sign.
\textbf{c}, Branch accuracy across coordinate noise $\sigma$ on rotating clusters and prograde binary--single scattering.}
\label{fig:unpaired}
\end{figure*}
To select the more probable spatial branch from $\mathcal{D}$, we form normalized edge coordinates $(R_{ij}/E_{ij}, V_{ij}/E_{ij})$ in Figure~\ref{fig:spatial}b and feed their differences $(\xi_1,\eta_1)$ and $(\xi_2,\eta_2)$ relative to edge $32$ into SR over $\{+, -, \times\}$. Across independent blocks, SR recovers the signed area $\xi_1\eta_2 - \xi_2\eta_1$. Multiplying by $E_{12}E_{32}E_{13} > 0$ gives the cubic determinant
\begin{equation}
  D = \det\begin{pmatrix}
    E_{12} & R_{12} & V_{12} \\
    E_{32} & R_{32} & V_{32} \\
    E_{13} & R_{13} & V_{13}
  \end{pmatrix}.
  \label{eq:detD}
\end{equation}
With parallelogram area $w_0 = \|x\times y\| > 0$ and spin $t = h/(2w_0)$, diagonalizing the planar velocity map reduces $\det G(2w_0 t)=0$ to a depressed quartic $g(t) = (A-t^2)(B-t^2) - (c-dt)^2 = 0$, where $(A,B,c)$ collect normal velocity entries fixed by $\mathcal{D}$ and $d$ is the planar expansion gap. Because $g$ lacks a cubic term, its slopes at roots $t_- < t_+$ satisfy $g'(t_-) + g'(t_+) = 2(t_- + t_+)(t_+ - t_-)^2$, while $D = 2w_0^3 dc$ shares the sign of $t_- + t_+$ and $L_+^2 - L_-^2$. Positive $D$ implies $p_+ > p_-$ and negative $D$ implies $p_- > p_+$, confining spatial triples to quadrants one and three of Figure~\ref{fig:transfer}a. Simulating the branch chosen by $\mathrm{sign}(D)$ attains Bayes risk $R^*$ with zero fitted parameters. Setting $D=0$ guides searches to twin pairs with identical energy and $|L|$ that eject different bodies in Figure~\ref{fig:spatial}c. Across six populations in Figure~\ref{fig:transfer}b, $\mathrm{sign}(D)$ matches the Jacobian mean and outperforms boosted trees, multilayer perceptrons, and logistic fits over all twenty-two cubic determinants.

\section{Unlabeled Anisotropic Learning}
\label{sec:unpaired}

Rotating star clusters and disk encounters introduce directional velocity structure that shifts branch odds away from velocity isotropy, as shown in Figure~\ref{fig:transfer}c. When true branch odds depart from nominal odds by a bounded factor $\Lambda \in [1/L, L]$, the nominal selector caps excess risk at $\frac{L-1}{L+1}\mathbb{P}(Y_- \neq Y_+)$. Under active measurement allocation, nominal ranking retains at least $L^{-2}$ of optimal squared-error reduction for noiseless branch bits and $L^{-4}$ under channel noise.

\paragraph{Three-edge prior reversal.}
An anisotropic velocity law can reverse the isotropic branch preference on fixed scalar readings. Take perpendicular unit position edges $(x,y)$ and edge rows $(E,R,V)$ equal to $(1,2,5)$, $(1,0,4)$, and $(2,2,5)$. Solving $\det G(h)=0$ yields candidate spins $t_- = 0$ and $t_+ = 1$. Velocity isotropy assigns probability $4/7$ to $t_+ = 1$ via Jacobian weighting, matching $\mathrm{sign}(D) > 0$. Under an out-of-plane velocity density proportional to $\omega_1^4$, however, the first relative velocity at $t_+ = 1$ lies entirely inside the triangle plane where $\omega_1 = 0$, concentrating the posterior on $t_- = 0$.

\paragraph{Unpaired radial and transverse cohorts.}
\begin{figure*}[t]
\centering
\includegraphics[width=.98\textwidth]{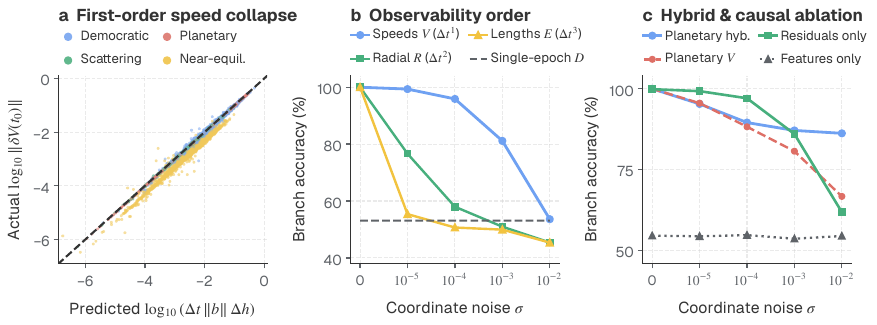}
\caption{\textbf{Two consecutive scalar epochs resolve the spatial branch in microseconds without priors.}
\textbf{a}, Across Newtonian regimes spanning seven orders of magnitude, two-branch backward speed separation $\|\delta V(t_0)\|$ collapses onto the first-order law $\Delta t\,\|b(E)\|\,\Delta h$ of Equation~\ref{eq:sep}.
\textbf{b}, On binary--single scattering, coordinate noise exhibits the exact separation hierarchy: speeds $V$ ($\Delta t^1$) $>$ radial rates $R$ ($\Delta t^2$) $>$ squared lengths $E$ ($\Delta t^3$).
\textbf{c}, Coplanar planetary hybrid noise transition alongside causal residual ablation on democratic triples.}
\label{fig:twosnap}
\end{figure*}
Swapping probability mass between $h_-$ and $h_+$ leaves $\mathcal{D}$ unchanged, so learning an anisotropic branch law requires an auxiliary projection. Two independent unlabeled cohorts sample the same population. One records radial projections $e_{ij}\cdot u_{ij}$, supplying planar expansion $s$ and shared geometric context $C$. The other records transverse projections $e_{ij}\cdot(n\times u_{ij})$ about the triangle normal $n$, supplying spin $t$. Tilting $p_\pm$ by $\exp\phi(C, t_\pm)$ yields the unpaired convex objective
\begin{align}
  \widehat{L}_\lambda(\phi) ={}& \underset{\text{radial}}{\mathrm{avg}}\,\log\!\sum_{j\in\{\pm\}} p_j e^{\phi(C, t_j)} \nonumber\\
  &- \underset{\text{transverse}}{\mathrm{avg}}\,\phi(C, t) + \frac{\lambda}{2}\|\phi\|^2.
  \label{eq:unpaired}
\end{align}
Because both cohorts sample the same population, the transverse average equals the expected score on the realized branch inside the radial cohort. That identity matches supervised log-loss up to a constant \citep{raghunathan2016}. For fixed $C$, feasible pairs $(s,t)$ lie on Lagrange's quartic oval $|z|^2 + 2r|z-f| = d$ in Figure~\ref{fig:unpaired}a, where alternating horizontal and vertical chords fail to close generically \citep{jaming2018}. The chord geometry identifies the branch posterior almost everywhere with $O(n^{-1/2})$ continuous-ridge excess risk. As $|f|/r$ approaches zero near the circular limit, a forty-five-degree projection $U = (S+T)/\sqrt{2}$ recovers $\mathbb{E}[ST] = \mathbb{E}[U^2] - \tfrac{1}{2}(\mathbb{E}[S^2]+\mathbb{E}[T^2])$ directly, while centering $t$ stabilizes estimation on nearly flat triangles. Across rotating clusters and prograde binary--single scattering \citep{hut1983}, minimizing Equation~\ref{eq:unpaired} without branch labels recovers prior-reversal states, halves downstream escape errors on rotating clusters, and holds under coordinate noise in Figure~\ref{fig:unpaired}b,c.

\section{Two-Epoch State Reconstruction}
\label{sec:twosnap}

\begin{figure*}[t]
\centering
\includegraphics[width=.985\textwidth]{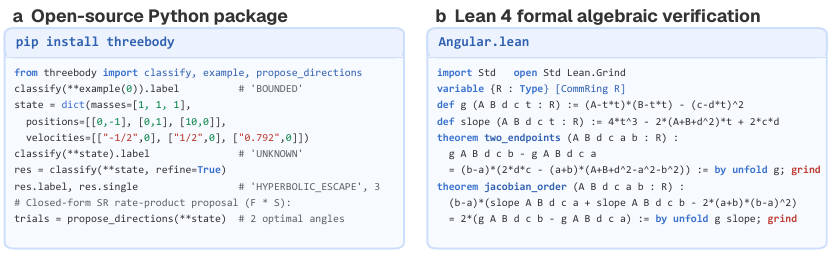}
\caption{\textbf{Companion open-source software interface and machine-checked algebraic proofs.}
\textbf{a}, The dependency-free \texttt{threebody} package accepts exact rational strings, certifies bounded and escaping states via analytical and polynomial-radical barriers with \texttt{refine=True}, and proposes optimal planar angles from the symbolic product $FS$.
\textbf{b}, Core depressed-quartic endpoint and Jacobian-slope identities verified over arbitrary commutative rings in Lean~4.}
\label{fig:software}
\end{figure*}

A single trajectory resolves its own spatial branch from two consecutive scalar epochs $\mathcal{D}(t_0)$ and $\mathcal{D}(t_1)$ separated by an unknown time lag $\Delta t = t_1 - t_0 > 0$. Put inverse-cube weights $F_i = E_i^{-3/2}$, cyclic masses $\mu = (m_3, m_1, m_2)$, and cyclic differences $J(v) = (v_2-v_3, v_3-v_1, v_1-v_2)$. Define the force-asymmetry vector $b(E) = \mu \odot J(F)$ and coefficients $a_i = -(M-\mu_i)F_i - \tfrac{1}{2}\mu_i(\sum_k F_k - F_i)$ for total mass $M$. Differentiating $(E, R, V)$ along Newton's equations gives a closed scalar ODE system in $(E, R, V, h)$:
\begin{align}
  \dot E &= 2R, \qquad \dot R = V + a\odot E - \tfrac{1}{2}b\odot J(E), \nonumber\\
  \dot V &= 2a\odot R + b\odot\big(h - J(R)\big),
  \label{eq:ode}
\end{align}
where $\dot h$ follows algebraically from $(m, E, F)$. Because $h$ enters $\dot V$ linearly along $b(E)$, backward integration from $t_1$ separates the two candidate histories ending at $\mathcal{D}(t_1)$ with branch gap $\Delta h = h_+ - h_-$ according to
\begin{align}
  \big(\delta V,\, \delta R,\, \delta E\big)_{t_0}
  ={}& \big(-\Delta t,\, \tfrac{1}{2}\Delta t^2,\, -\tfrac{1}{3}\Delta t^3\big)\,b(E)\,\Delta h \nonumber\\
  &+ O(\Delta t^4).
  \label{eq:sep}
\end{align}

\begin{table}[b]
\centering
\caption{\textbf{Single-epoch versus two-epoch branch accuracy and fate errors.} Clean test accuracy (\%) and verified downstream fate errors.}
\label{tab:twosnap}
\small
\setlength{\tabcolsep}{4.3pt}
\begin{tabular}{lcccc}
\toprule
\textbf{Regime} & \textbf{Det.\ $D$} & \textbf{Two-Epoch} & \textbf{$D$ Err.} & \textbf{2-Ep.\ Err.} \\
\midrule
Democratic & $57.0$ & $100.0$ & $72$ & $0$ \\
Scattering & $53.1$ & $100.0$ & $196$ & $0$ \\
Hierarchical & $56.0$ & $100.0$ & $0$ & $0$ \\
Inclined plan. & $56.5$ & $100.0$ & $0$ & $0$ \\
Coplanar plan. & $87.7$ & $100.0$ & $0$ & $0$ \\
Equilateral & $56.7$ & $100.0$ & $0$ & $0$ \\
\bottomrule
\end{tabular}
\end{table}

\paragraph{Observability hierarchy and hybrid selection.}
Because $h$ perturbs accelerations immediately along $b(E)$, relative speeds separate at first order in $\Delta t$. Radial rates follow at second order and squared distances at third order. Figure~\ref{fig:twosnap}a,b confirms both the seven-decade collapse onto $\Delta t\,\|b(E)\|\,\Delta h$ and the resulting noise hierarchy. Expanding Equation~\ref{eq:ode} to degree eight \citep{biscani2021} at both endpoints $h_\pm$ and minimizing projective speed-ratio residuals over $\Delta t$ reconstructs the elapsed time and spatial state in $25\text{--}36\,\mu\mathrm{s}$ per triple with zero training.

We test two-epoch reconstruction across six unapproximated Newtonian regimes: democratic virial triples, binary--single encounters, hierarchical stellar triples, inclined and coplanar planetary systems, and exact equilateral starts. Outcome labels require agreement between adaptive fourth-order Yoshida symplectic integrations \citep{yoshida1990} at step sizes $\delta$ and $\delta/2$ under the escape barrier of \citet{escape}. As summarized in Table~\ref{tab:twosnap}, noiseless two-epoch reconstruction resolves the spatial branch across every regime and removes every verified fate error on democratic triples and binary--single encounters. Equation~\ref{eq:sep} also sets the noise floor: first-order speed separation vanishes on equilateral triangles where $b \equiv 0$ and scales with the smaller planet mass in planetary systems. Weighting Taylor residuals against the learned single-epoch prior via $\kappa = d_{\mathrm{proj}}/\sigma$, where $d_{\mathrm{proj}}$ is the first-order projective speed gap, transitions smoothly under noise, while causal ablations trace the clean gain to the residuals in Figure~\ref{fig:twosnap}c.

\section{Open-Source Package and Proofs}
\label{sec:software}

The pure-Python \texttt{threebody} package distributes these discovered variables and algebraic criteria with zero external dependencies, as illustrated in Figure~\ref{fig:software}a. Its \texttt{classify} interface accepts exact integers, rational strings, \texttt{Fraction}, \texttt{Decimal}, or floating-point coordinates in two or three dimensions. Preserving exact rational inputs avoids binary rounding near decision boundaries while analytical energy, geometry, and radial polynomial-radical escape barriers \citep{escape} evaluate inside arbitrary-precision square-root enclosures. Two operating modes separate analytical barriers via \texttt{mode="analytic"} from precomputed interval neighborhoods via \texttt{mode="research"}, returning structured \texttt{BOUNDED}, \texttt{HYPERBOLIC\_\allowbreak ESCAPE}, or \texttt{UNKNOWN} records ready for JSON output via \texttt{to\_dict}.

Each release also benchmarks body-relabeling consistency across all six permutations on canonical test states alongside automated regression suites. For batch runs, \texttt{classify\_\allowbreak many} and the command-line interface process JSON Lines streams reproducibly. On planar triples, \texttt{direction\_\allowbreak features} and \texttt{propose\_\allowbreak directions} evaluate the contraction-stretching rates $(F, S)$ and return their two closed-form maximizing velocity angles without trajectory integration. Every algebraic identity underlying the paper and software compiles in Lean~4 with zero extra axioms. The formal modules \texttt{Angular.lean} in Figure~\ref{fig:software}b and \texttt{PriorShift.lean} verify the signed-area determinant, depressed-quartic Jacobian order, prior-shift risk bounds, forty-five-degree mixed moments, and equilateral force-asymmetry cancellation.

\section{Related Work}
\label{sec:related}

Counterexample-driven symbolic regression repairs candidate formulas at isolated inputs \citep{counter}, while large language models propose equation skeletons from domain priors \citep{llmsr}. Both lines of work treat the input feature space as fixed. Our discovery loop instead uses exact symmetries of a fitted symbolic expression to construct paired trajectories whose inputs match and whose dynamical fates diverge, turning formula ties into an experimental design rule that uncovers missing coordinates. Connecting this loop to classical three-body distance reductions \citep{chenciner}, indirect supervision from unlabeled marginals \citep{raghunathan2016,jaming2018}, and high-order Taylor astrodynamics \citep{biscani2021} resolves spatial branch ambiguity across both population cohorts and consecutive scalar epochs.

\section{Limitations}
\label{sec:limitations}

Our two-branch Gram characterization relies on known masses and noncollinear three-body triangles, whereas four or more gravitating bodies induce positive semidefinite fibers of higher dimension rather than a binary endpoint choice. In addition, the degree-eight two-epoch Taylor solver targets short collision-free intervals within its local convergence radius and falls back smoothly to the learned single-epoch prior when equilateral symmetry or small planetary mass ratios attenuate first-order speed separation.

\section{Conclusion and Discussion}
\label{sec:conclusion}

Paired three-body simulations turn exact invariance ties of symbolic regression into a constructive discovery loop. Across successive planar and spatial rounds, this loop isolates dynamic contraction and stretching rates with closed-form optimal orientations, characterizes the two-branch Gram fiber of Lagrange's cross-scalar, recovers the cubic signed-area determinant via symbolic regression, identifies anisotropic branch laws from unlabeled cohorts and two-epoch residuals, and ships certified tools in \texttt{threebody}.

More broadly, whenever partial observations leave a physical state on a multi-branch geometric fiber, symbolic models fitted to invariant observables exhibit exact ties across diverging trajectories. Treating those ties as paired experimental designs rather than irreducible noise exposes the hidden coordinates needed for certified physical modeling.

\label{main-text-end}
\clearpage
\bibliography{references}

\begin{thebibliography}{15}
\providecommand{\natexlab}[1]{#1}
\providecommand{\url}[1]{\texttt{#1}}
\expandafter\ifx\csname urlstyle\endcsname\relax
  \providecommand{\doi}[1]{doi: #1}\else
  \providecommand{\doi}{doi: \begingroup \urlstyle{rm}\Url}\fi

\bibitem[Biscani \& Izzo(2021)Biscani and Izzo]{biscani2021}
Biscani, F. and Izzo, D.
\newblock Revisiting high-order {Taylor} methods for astrodynamics and
  celestial mechanics.
\newblock \emph{Monthly Notices of the Royal Astronomical Society},
  504\penalty0 (2):\penalty0 2614--2628, 2021.
\newblock \doi{10.1093/mnras/stab1032}.

\bibitem[B{\l}{\k{a}}dek \& Krawiec(2023)B{\l}{\k{a}}dek and Krawiec]{counter}
B{\l}{\k{a}}dek, I. and Krawiec, K.
\newblock Counterexample-driven genetic programming for symbolic regression
  with formal constraints.
\newblock \emph{IEEE Transactions on Evolutionary Computation}, 27\penalty0
  (5):\penalty0 1327--1339, 2023.
\newblock \doi{10.1109/TEVC.2022.3205286}.

\bibitem[Chenciner(2013)]{chenciner}
Chenciner, A.
\newblock The {Lagrange} reduction of the {$N$}-body problem, a survey.
\newblock \emph{Acta Mathematica Vietnamica}, 38\penalty0 (1):\penalty0
  165--186, 2013.
\newblock \doi{10.1007/s40306-013-0010-7}.

\bibitem[Chenciner \& Montgomery(2000)Chenciner and Montgomery]{eight}
Chenciner, A. and Montgomery, R.
\newblock A remarkable periodic solution of the three-body problem in the case
  of equal masses.
\newblock \emph{Annals of Mathematics}, 152\penalty0 (3):\penalty0 881--901,
  2000.
\newblock \doi{10.2307/2661357}.

\bibitem[Cranmer(2023)]{cranmer2023}
Cranmer, M.
\newblock Interpretable machine learning for science with {PySR} and
  {SymbolicRegression.jl}.
\newblock \emph{\href{https://arxiv.org/abs/2305.01582}{arXiv:2305.01582}},
  2023.

\bibitem[de~Moura \& Ullrich(2021)de~Moura and Ullrich]{lean}
de~Moura, L. and Ullrich, S.
\newblock The {Lean} 4 theorem prover and programming language.
\newblock In \emph{Automated Deduction -- CADE 28}, pp.\  625--635, 2021.
\newblock \doi{10.1007/978-3-030-79876-5_37}.

\bibitem[Friedman(2001)]{boost}
Friedman, J.~H.
\newblock Greedy function approximation: A gradient boosting machine.
\newblock \emph{The Annals of Statistics}, 29\penalty0 (5):\penalty0
  1189--1232, 2001.
\newblock \doi{10.1214/aos/1013203451}.

\bibitem[Hut \& Bahcall(1983)Hut and Bahcall]{hut1983}
Hut, P. and Bahcall, J.~N.
\newblock Binary-single star scattering. {I}. {Numerical} experiments for equal
  masses.
\newblock \emph{The Astrophysical Journal}, 268:\penalty0 319--341, 1983.
\newblock \doi{10.1086/160956}.

\bibitem[Jaming \& Kellay(2018)Jaming and Kellay]{jaming2018}
Jaming, P. and Kellay, K.
\newblock A dynamical system approach to {Heisenberg} uniqueness pairs.
\newblock \emph{Journal d'Analyse Math{\'e}matique}, 134\penalty0 (1):\penalty0
  273--301, 2018.
\newblock \doi{10.1007/s11854-018-0010-6}.

\bibitem[Johansson(2017)]{arb}
Johansson, F.
\newblock {Arb}: Efficient arbitrary-precision midpoint-radius interval
  arithmetic.
\newblock \emph{IEEE Transactions on Computers}, 66\penalty0 (8):\penalty0
  1281--1292, 2017.
\newblock \doi{10.1109/TC.2017.2690633}.

\bibitem[Marchal et~al.(1984)Marchal, Yoshida, and Sun]{escape}
Marchal, C., Yoshida, J., and Sun, Y.-S.
\newblock Three-body problem: A test of escape valid even for very small mutual
  distances.
\newblock \emph{Acta Astronautica}, 11\penalty0 (7--8):\penalty0 415--422,
  1984.
\newblock \doi{10.1016/0094-5765(84)90082-1}.

\bibitem[Raghunathan et~al.(2016)Raghunathan, Frostig, Duchi, and
  Liang]{raghunathan2016}
Raghunathan, A., Frostig, R., Duchi, J., and Liang, P.
\newblock Estimation from indirect supervision with linear moments.
\newblock In \emph{International Conference on Machine Learning}, pp.\
  2568--2577, 2016.

\bibitem[Ruan et~al.(2026)Ruan, Xu, Gao, Liu, Guo, Wen, and Sun]{pse}
Ruan, K., Xu, Y., Gao, Z.-F., Liu, Y., Guo, Y., Wen, J.-R., and Sun, H.
\newblock Discovering physical laws with parallel symbolic enumeration.
\newblock \emph{Nature Computational Science}, 6\penalty0 (1):\penalty0 53--66,
  2026.
\newblock \doi{10.1038/s43588-025-00904-8}.

\bibitem[Shojaee et~al.(2025)Shojaee, Meidani, Gupta, Farimani, and
  Reddy]{llmsr}
Shojaee, P., Meidani, K., Gupta, S., Farimani, A.~B., and Reddy, C.~K.
\newblock {LLM-SR}: Scientific equation discovery via programming with large
  language models.
\newblock In \emph{International Conference on Learning Representations}, 2025.

\bibitem[Yoshida(1990)]{yoshida1990}
Yoshida, H.
\newblock Construction of higher order symplectic integrators.
\newblock \emph{Physics Letters A}, 150\penalty0 (5--7):\penalty0 262--268,
  1990.
\newblock \doi{10.1016/0375-9601(90)90092-3}.

\end{thebibliography}
\bibliographystyle{preprint}

\end{document}